\documentclass[aps,prl,twocolumn,superscriptaddress]{revtex4}

\usepackage{mathrsfs}
\usepackage{graphicx}
\usepackage{bm}
\usepackage{threeparttable}
\usepackage{amsmath,amssymb}
\usepackage{color}
\usepackage{epstopdf}
\usepackage[hidelinks]{hyperref}
\usepackage[draft]{changes}
\usepackage{xcolor}
\setaddedmarkup{\textcolor{red}{\uline{#1}}}
\setdeletedmarkup{\textcolor{blue}{\sout{#1}}} 

\begin{document}

\title{Emergent Ising criticality in chirality-reversing active spinner lattices}
\author{Longfei Li}
\thanks{These authors contributed equally to this work.}
\email{longfeili@iphy.ac.cn}
\affiliation{Beijing National Laboratory for Condensed Matter Physics and Laboratory of Soft Matter Physics, Institute of Physics, Chinese Academy of Sciences, Beijing 100190, China}

\author{Xin Wu}
\thanks{These authors contributed equally to this work.}
\affiliation{Beijing National Laboratory for Condensed Matter Physics and Laboratory of Soft Matter Physics, Institute of Physics, Chinese Academy of Sciences, Beijing 100190, China}
\affiliation{School of Physical Sciences, University of Chinese Academy of Sciences, Beijing 100049, China}

\author{Peng Liu}
\email{liupeng@bit.edu.cn}
\affiliation{School of Physics, Beijing Institute of Technology, Beijing 100081, China}

\author{Mingcheng Yang}
\email{mcyang@iphy.ac.cn}
\affiliation{Beijing National Laboratory for Condensed Matter Physics and Laboratory of Soft Matter Physics, Institute of Physics, Chinese Academy of Sciences, Beijing 100190, China}
\affiliation{School of Physical Sciences, University of Chinese Academy of Sciences, Beijing 100049, China}

\begin{abstract}
Active spinner fluids display anomalous transport analogous to that of electronic Hall systems. This analogy raises a natural question: can classical active spinners likewise exhibit the collective ordering and critical behavior of electronic spin systems, as in the Ising model? Here, we study a square lattice of inertial active spinners whose chirality flips through the interplay of thermal fluctuations, interparticle tangential coupling, and an external driving field. Despite the intrinsically nonequilibrium dynamics, numerical simulations reveal continuous ferromagnetic and antiferromagnetic transitions upon varying temperature, as well as a first-order transition driven by an external torque. The extracted critical exponents place the continuous transitions in the two-dimensional Ising universality class, corroborated by dynamic renormalization group analysis. These findings demonstrate how equilibrium Ising criticality emerges from nonequilibrium rotational dynamics.
\end{abstract}

\pacs {}
\maketitle

\emph{Introduction.}---Chiral active matter---composed of persistently self-spinning agents ranging from rotating microorganisms and synthetic colloidal rotors to driven chiral grains---operates intrinsically far from equilibrium while breaking both time-reversal and parity symmetries~\cite{Grzybowski2000nature,Tsai2005prl,Elgeti2015rpp,Markovich2019njp}. Remarkably, these broken symmetries render two-dimensional (2D) active spinner systems compelling macroscopic, classical counterparts to correlated electronic systems, particularly Hall fluids~\cite{Avron1995prl,Hoyos2012prl,Thouless1982prl,Chang2013science,Haldane1988prl,Liu2016ar,Abdoli2020pre}. Through interparticle tangential interactions that mimic spin-spin and spin-orbit couplings, chiral active fluids reproduce a striking array of electronic transport hallmarks, including nondissipative odd (Hall) viscosity~\cite{Avron1998jsp,Banerjee2017nc,Markovich2021prl,Han2021np,Soni2019np,Fruchart2023arcmp}, robust chiral edge modes~\cite{Souslov2019prl,Yang2020pre,Liu2020pnas,Yang2021prl}, odd diffusion~\cite{Hargus2021prl,Kalz2022prl,Hargus2025prl}, and transverse Hall-like transport~\cite{Lou2022pnas,Reichhardt2022epl,Poggioli2023prl}. While this physical analogy has proved remarkably fruitful for nonequilibrium transport and hydrodynamics, a interesting and fundamental question remains: does the correspondence between active spinners and electronic spin systems extend beyond transport to encompass collective ordering and critical phase transitions---paradigmatically exemplified by the ferromagnetic, antiferromagnetic, and paramagnetic phases of the lattice Ising model?

Addressing this question exposes a fundamental limitation of conventional chiral active matter. To date, most studies have assigned each spinner a driving torque or angular velocity of fixed sign, treating chirality as a quenched, conserved attribute. Although fixed-chirality systems exhibit rich off-lattice nonequilibrium phases---such as shear-induced striping~\cite{Zhao2021prr,Ding2024research}, hyperuniform states~\cite{Lei2019sa,Huang2021pnas,Liu2023cpl,Liu2025sm}, spontaneous demixing in binary mixtures~\cite{Nguyen2014prl,Sabrina2015sm,Spellings2015pnas,Scholz2018nc,Scholz2021sa,Yeo2015prl,Yeo2016sm,Hrishikesh2022cp}, and self-organized coherent structures~\cite{Zuiden2016pnas,Goto2015nc,Shen2019sm,Shen2020prr,Cid2021prr}---their collective ordering relies on spatial particle transport rather than local spin reversal. Consequently, conserving individual handedness inherently precludes the nonconserved spin-flip dynamics underlying lattice Ising systems. Unlocking Ising-like phase behavior therefore requires elevating chirality from a static parameter to an evolving, flippable dynamical degree of freedom. Although spontaneous chirality switching has been observed in a few active systems~\cite{Ordemann2003pa,Takagi2013prl,Narinder2018prl}, how flippable chirality governs collective ordering and phase transitions remains largely unexplored.

Here, we bridge chiral active matter and lattice spin magnetism by introducing variable-chirality inertial active spinners arranged on a square lattice. Through the interplay of thermal fluctuations, interparticle tangential coupling, and external driving, each spinner can spontaneously reverse its angular velocity without spatial rearrangement. Despite the intrinsically nonequilibrium and nonconservative nature of the rotational dynamics, we uncover phase behavior remarkably consistent with the equilibrium 2D Ising model~\cite{Onsager1944pr,Schultz1964rmp,Mccoy1973book,Binder2002book}: varying temperature drives a continuous (second-order) transition into either a ferromagnetic or an antiferromagnetic ordered state, dictated by the interparticle tangential coupling, while applying an external torque induces a first-order transition. Crucially, the measured critical exponents place this continuous transition within the 2D Ising universality class. Furthermore, a dynamic renormalization group analysis confirms this universality, elucidating how equilibrium Ising criticality emerges at large scales from microscopic nonequilibrium rotational dynamics. Our findings extend the analogy between active spinners and electronic spin systems from anomalous transport to collective phase transitions and critical phenomena, establishing a minimal, experimentally realizable platform for exploring nonequilibrium and classical Ising physics.

\begin{figure}[t]
	\includegraphics[width=0.48\textwidth]{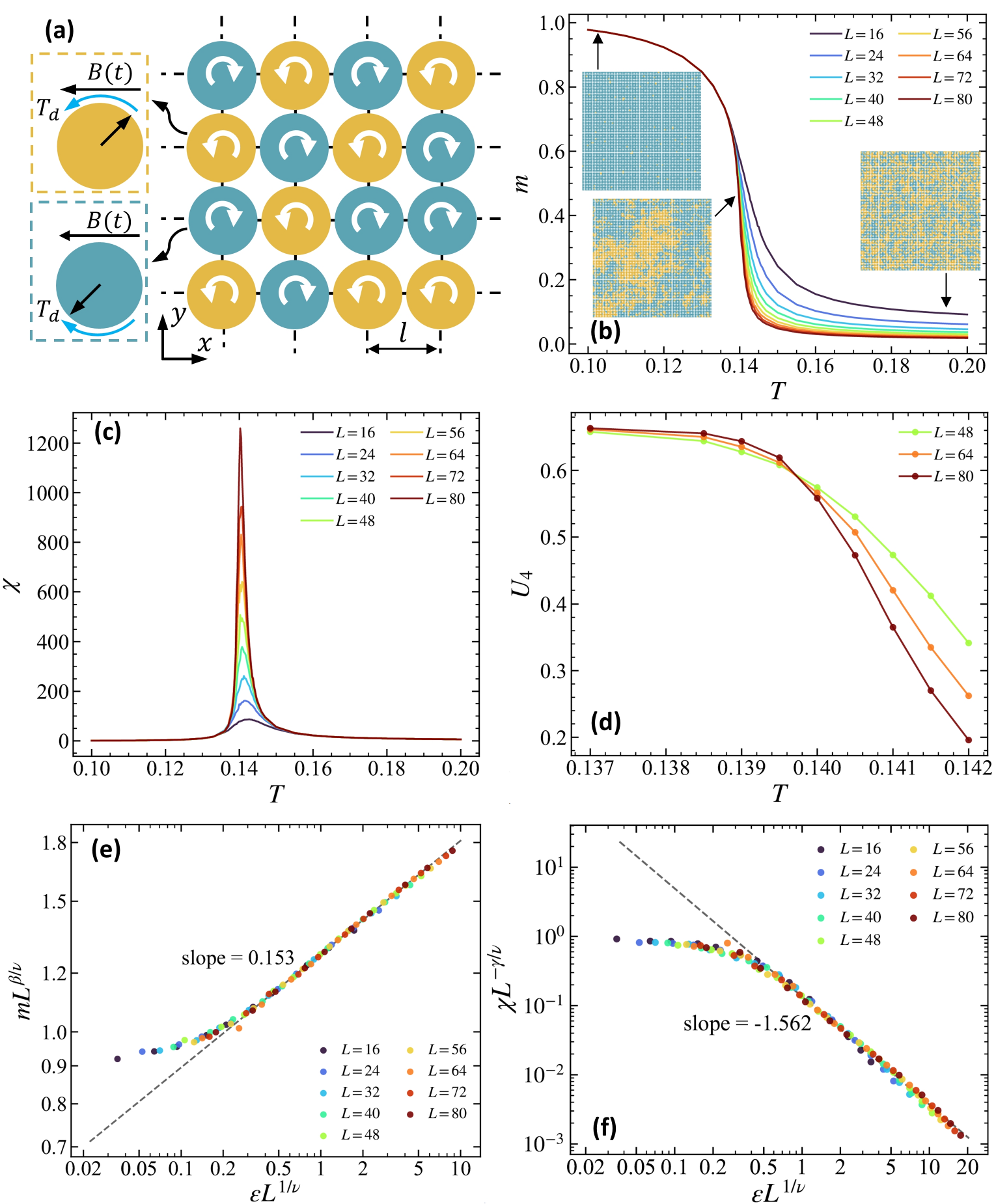}
	\caption{(a) Illustration of antiferromagnetic-like spinner system consisting of inertial magnetized disks arranged on a square lattice with a lattice constant $l$. An oscillating magnetic field ${\bm B}(t)$ can exert a counterclockwise or clockwise driving torque ${\bm T}_d$ on disk, which depends on the angle between the disk's magnetic moment $\mu_0{\bm n}$ (black arrow) and the magnetic ${\bm B}$, as depicted in the dashed boxes. For visual clarity, disks rotating clockwise are colored blue, whereas those rotating counterclockwise are colored yellow. (b)-(d) Magnetization, susceptibility, and Binder cumulant, as a function of temperature across different system sizes. Inset: snapshots of staggered magnetization. (e) and (f) Finite-size scale for magnetization and susceptibility.}
	\label{Fig1}
\end{figure}

\emph{Model.}---Our active spinner system comprises $N$ inertial magnetized disks, each with mass $m_0$, diameter $\sigma$, and a magnetic dipole moment $\mu_0$. These disks are arranged on a $L \times L$ square lattice of lattice constant $l$ with periodic boundary conditions, as illustrated in Fig.~\ref{Fig1}(a). The system is subjected to a horizontal, alternating magnetic field, ${\bm B}(t) = B_0 {\rm sgn}[\sin(\omega_0 t)] \hat{\bm e}_x$, where $\hat{\bm e}_x$ is the $x$-direction unit vector, and ${\rm sgn}[\cdot]$ and $\omega_0$ denote the sign function and the oscillating frequency, respectively. The disks are immersed in an environment exerting both stochastic and drag torques. The dynamics of the magnetic dipole orientation ${\bm n}_i = [\cos \theta_i, \sin \theta_i]$ for disk $i$ at ${\bm r}_{i}$ (with frozen translational degrees of freedom) can be described by
\begin{equation}
	\label {eq1}
	\begin{split}
		I \ddot{\theta}_i = [\mu_0 {\bm n}_i \times {\bm B} - \textstyle \sum_{j}  \frac{{\bm r}_{ij}}{2} \times {\bm f}_j] \cdot \hat{\bm e}_z - \gamma_r \dot{\theta}_i + \zeta_i.
	\end{split}
\end{equation}
Here $I = m_0\sigma^2/8$ and $\gamma_r$ represent the moment of inertia and the rotational friction coefficient from environment, respectively; $\mu_0 {\bm n}_i \times {\bm B}$ indicates the external magnetic driving torque; $- \textstyle \sum_{j}  ({\bm r}_{ij} / 2) \times {\bm f}_j$ sums the interaction torques arising from the frictional force ${\bm f}_j$ exerted by the nearest-neighbor disk $j$. Specifically, ${\bm f}_j = \gamma_f(\dot{\theta}_i + \dot{\theta}_j) (\hat{\bm e}_z \times {\bm r}_{ij})/2$, where $\gamma_f$ is the interparticle transverse friction coefficient and ${\bm r}_{ij} = {\bm r}_{i} - {\bm r}_{j}$~\cite{Han2021np}. Consequently, the interparticle frictional force and resulting interaction torque weaken (strengthen) when the adjacent disks rotate in opposite (same) directions. This suggests that a configuration of disk pairs with opposite angular velocities (and hence chiralities) is mechanically favorable, and we refer to this as an \emph{antiferromagnetic-like} coupling. Additionally, $\zeta_i$ is the stochastic torque satisfying $\langle \zeta_i \rangle = 0$ and $\langle \zeta_i(t) \zeta_i(t') \rangle = 2k_BT \gamma_r \delta(t-t')$, with $T$ the temperature and $k_B = 1$ the Boltzmann constant. For simplicity, the magnetic dipole-dipole interaction between spinners is neglected.

A key feature of the present spinner model is the uniaxial oscillatory driving magnetic field, which is in contrast to the extensively studied case of the unidirectionally rotating magnetic fields. This design allows the reverse of driving torque, determined by the angle between the magnetic dipole orientation ${\bm n}$ and the magnetic field ${\bm B}$. Specifically, the magnetic driving torque reverses once this angle exceeds $\pi$, facilitating an \textit{automatic} flipping of the disk's spin [inset in Fig.~\ref{Fig1}(a)]. Stochastic noise and interaction torques become significant factors for changing the disk's chirality via affecting the orientation ${\bm n}$. Thus, our system not only enables the automatic switching of spin direction---akin to a classical physical realization of the Ising model---but also exhibits explicit spin and \textit{genuine} continuous flipping dynamics. This switching is analogous to the change in the  in-plane rolling direction observed for ferromagnetic rollers on a substrate subjected to a vertical alternating magnetic field~\cite{Kaiser2017sa,Luo2025prl}, as well as the relaxation of the rotational direction of the athermal Quincke hula-hoop induced by strong inter-motor coupling~\cite{Braun2026np}.

To demonstrate the significant role of flippable chirality, we performed Brownian dynamics simulations based on Eq.~(\ref{eq1}). Throughout this work, the following parameters were used: $m_0 = 500$, $\sigma = 1$, $\mu_0 = 1$, $B_0 = 30$, $\omega_0 = 0.5$, $\gamma_r = 33.3$, $\gamma_f = 2.8$, and $l = 1.1$.

\emph{Simulation results.}---Following the traditional Ising model, we characterize the system using two primary quantities: the ensemble-averaged `magnetization' per spin, $m$, and magnetic susceptibility, $\chi$. Magnetization is defined as $m = \langle |M| \rangle / N $, where $N = L \times L$ is the number of disks and $M$ is the total staggered magnetization of the system, given by $M = \sum_{i} (-1)^{j+k} {\rm sgn} [\dot{\theta}_i]$ with $(j,k)$ being the lattice coordinates of disk $i$.  The staggered magnetization $M$ is chosen because the interaction between adjacent disks is antiferromagnetic type in nature. For computational convenience, we evaluate the susceptibility as $\chi = (\langle M^2 \rangle - \langle |M| \rangle^2)/(Nk_BT)$, which coincides with the standard susceptibility below the critical temperature $T_c$ and approximates it above $T_c$. Note that the magnetization ($m$ and $M$) here refers to the `spin' order parameter, defined by binarizing the disks' angular velocity ($ {\rm sgn} [\dot{\theta}]$), which is distinct from the intrinsic magnetic moment $\mu_0{\bm n}$.

Figures~\ref{Fig1}(b) and (c) show the temperature dependence of $m$ and $\chi$ across different system sizes, respectively. Like the equilibrium Ising model, our system undergoes an antiferromagnetic-paramagnetic phase transition as the temperature increases. Notably, the system exhibits pronounced critical behavior, characterized by divergent magnetic susceptibility peaks and the emergence of scale-invariant clusters of staggered magnetization near the transition temperature. The similarity between our systems and the Ising model raises the question: do both systems share the same universality class.

To address this question, we first determine the critical temperature $T_c$ via analyzing the fourth-order Binder cumulant, $U_4 = 1 - \langle M^4 \rangle / (3 \langle M^2 \rangle^2)$ for different lattice sizes~\cite{Binder1981zfpbcm}, as plotted in Fig.~\ref{Fig1}(d). The intersection of $U_4$ curves indicates $T_c \approx 0.1398$, consistent with the peak of $\chi$ shown in Fig.~\ref{Fig1}(c). With the $T_c$, we consider that finite-size scaling (FSS) holds for the present active spinner system and use it to determine the critical exponents. Following standard FSS theory~\cite{Landau2021book}, the magnetization and susceptibility scale as $m = L^{-\beta/\nu}f_m(\epsilon L^{1/\nu})$ and $\chi = L^{\gamma/\nu}f_{\chi}(\epsilon L^{1/\nu})$, respectively, with reduced temperature $\epsilon = (T_c - T)/T_c$, where the scaling functions follow $f_m(x) \sim x^{\beta}$ and $f_{\chi}(x) \sim x^{-\gamma}$. By plotting the scaled variables, the data for different lattice sizes $L$ collapse onto a single master curves [Figs.~\ref{Fig1}(e) and \ref{Fig1}(f)], yielding $\beta \approx 0.153$, $\nu \approx 1.007$ and $\gamma \approx 1.56$. These estimates are comparable to the exact 2D equilibrium Ising model ($\beta = 0.125 \ (1/8)$, $\nu = 1$ and $\gamma = 1.75\ (7/4)$)~\cite{Landau1976prb}. Such quantitative consistency indicates that the critical behavior of the present system falls into the 2D Ising universality class, which is further confirmed by the dynamic renormalization group (RG) theory later.

Importantly, the observed Ising-like critical behavior does not rely on binarizing the spinner chirality as ${\rm sgn} [\dot{\theta}_i]$. To verify this, we alternatively characterize each spinner by its angular velocity averaged over half a field cycle: $\bar{\dot{\theta}} = (\omega_0/\pi)\int_{t_0}^{t_0 + \pi/\omega_0} \dot{\theta} {\rm d}t$, where $t_0$ denotes the instant of magnetic field reversal. The resulting magnetization $m$ and susceptibility $\chi$ constructed from the continuous $\bar{\dot{\theta}}$ exhibit the same phase behavior and finite-size scaling as their binarized counterparts (not shown). The Ising-like criticality is therefore robust against the specific representation of the spin degree of freedom.

\begin{figure}[t]
	\includegraphics[width=0.48\textwidth]{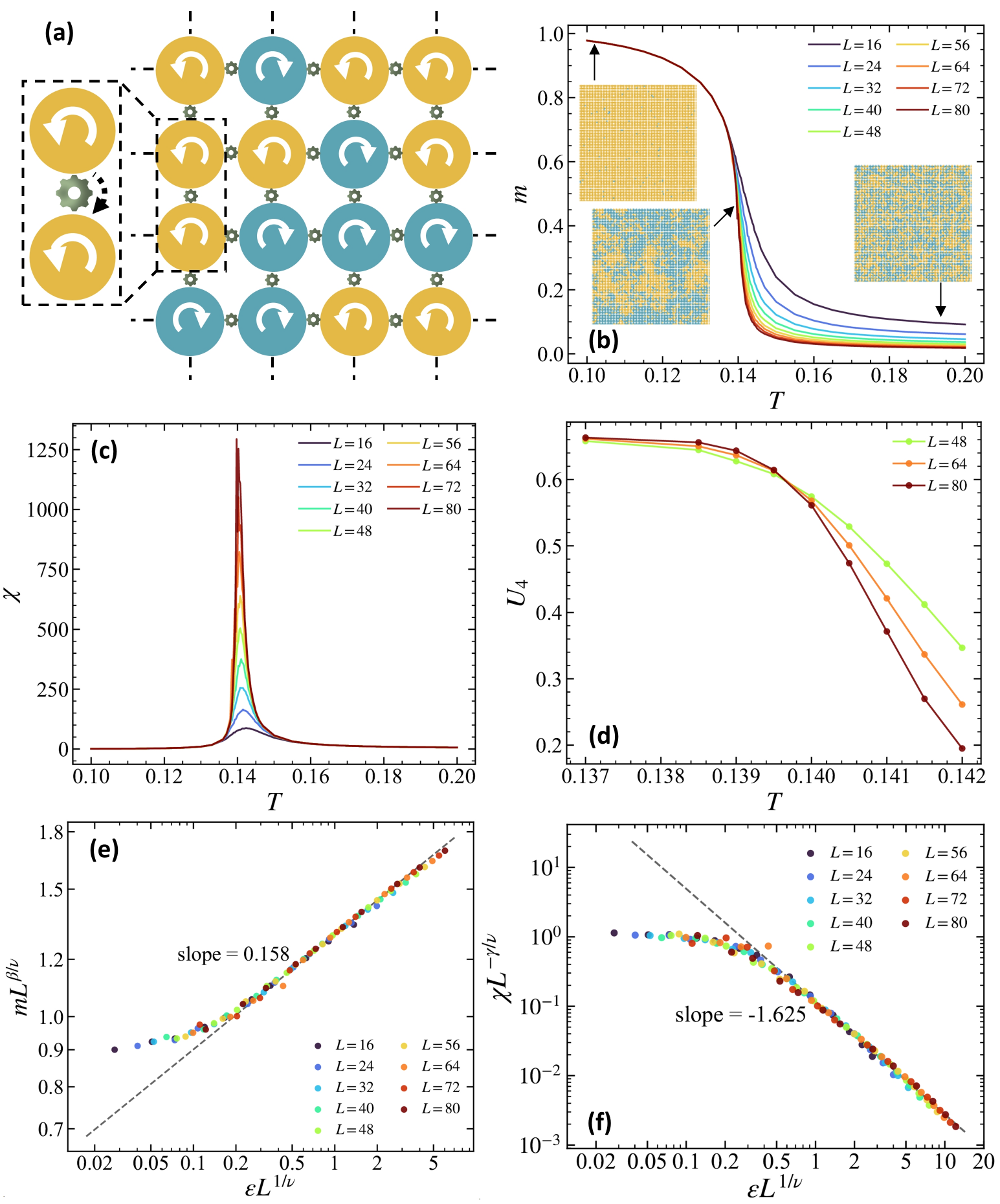}
	\caption{(a) Schematic of a proposed ferromagnetic-like spinner system design. The key distinction from aforementioned antiferromagnetic analog is the incorporation of passive and freely rotating (yet spatially pinned) gears between each pair of magnetized disks. These gears mediate an effective ferromagnetic-like interaction between adjacent disks, as depicted in the dashed box. (b)-(f) Phase behavior of the ferromagnetic-like spinner system. The results agree well with those of the antiferromagnetic counterpart within statistical error.}
	\label{Fig2}
\end{figure}

The preceding analysis focused on the phase behavior of spinning disks with antiferromagnetic-like interactions, drawing a comparison with the equilibrium antiferromagnetic Ising model. We can also emulate ferromagnetic behavior by modifying the inter-disk interactions. A protocol for achieving this transformation is illustrated in Fig.~\ref{Fig2}(a). Based on the previous antiferromagnetic-like system, a passive and freely rotating transmission gear is placed at the midpoint between adjacent disks. This effectively convert the two sequential antiferromagnetic-like interactions (disk-gear and gear-disk) into an effective ferromagnetic interaction (co-directional rotation) between the disks [see the magnified view in Fig.~\ref{Fig2}(a)]. In this way, the ferromagnetic-type active spinner system is readily realized. The governing equation of ferromagnetic-like system retains the same as form in Eq.~(\ref{eq1}), but the effective tangential force ${\bm f}_j$, exerted on disk $i$ by its nearest-neighbor disk $j$, is now modeled as ${\bm f}_j = \gamma_f(\dot{\theta}_i - \dot{\theta}_j) (\hat{\bm e}_z \times{\bm r}_{ij}) / 2$. 

Proceeding analogously for the ferromagnetic system, we calculate the average magnetization per disk [Fig.~\ref{Fig2}(b)], $m$, and the susceptibility [Fig.~\ref{Fig2}(c)], $\chi$, and meanwhile locate the critical temperature, $T_c$, via the Binder cumulant [Fig.~\ref{Fig2}(d)], $U_4$. Here, the total magnetization is redefined as $M = \sum_{i} {\rm sgn} [\dot{\theta}_i]$. The intersection of $U_4$ curves yields $T_c \approx 0.1398$, and the subsequent finite-size scaling analysis [Figs.~\ref{Fig2}(e)-(f)] determines the critical exponents to be $\nu \approx 0.922$ for correlation length, $\beta \approx 0.158$ for magnetization, and $\gamma \approx 1.63$ for susceptibility. These values are consistent with those of the antiferromagnetic-like system within statistical errors---a direct consequence of the symmetry between the two systems, reminiscent of the mapping between equilibrium ferromagnetic and antiferromagnetic Ising models. As expected for the Ising-like universality class, the critical exponents extracted from our two systems naturally satisfy the hyperscaling relation, $2\beta + \gamma = d\nu$, within numerical accuracy. Given these equivalences, the following simulation studies on fluctuation-dissipation relation and discontinuous phase transition are confined to the ferromagnetic-like spinner system.

In the equilibrium Ising model, the fluctuation-dissipation theorem relates the zero-field spontaneous magnetization fluctuations to the response of magnetization to an external field $H$. In finite systems, the calculation of magnetization fluctuations typically employs distinct formulas across the transition: $\partial m / \partial H = (\langle M^2 \rangle - \langle |M| \rangle^2)/Nk_BT$ below $T_c$, whereas $\partial m / \partial H = \langle M^2 \rangle/Nk_BT$ above $T_c$~\cite{Binder2012book}. This discrepancy arises from the finite-size effects. Actually, a consistent treatment can be achieved by restricting the ensemble average to the positive magnetization branch, yielding a unified expression applicable for any temperature: $\partial m_{+} / \partial H = (\langle M_{+}^2 \rangle - \langle M_{+} \rangle^2)/Nk_BT$. Below, we employ such a scheme to investigate whether the fluctuation-dissipation relation holds in our active spinner system.  

In the present system, the `spin' is characterized by the direction of disk's angular velocity, mainly determined by the net torque acting on it. Therefore, the role of an external field in the Ising model can be mimicked by applying a constant bias torque $\tau_0$ to each disk. Consequently, the governing equation of disk $i$ is updated as
\begin{equation}
	\label {eq2}
	\begin{split}
		I \ddot{\theta}_i = [\mu_0 {\bm n}_i \times {\bm B} + \tau_0 - \textstyle \sum_{j}  ({\bm r}_{ij} / 2) \times {\bm f}_j] \cdot \hat{\bm e}_z - \gamma_r \dot{\theta}_i + \zeta_i.
	\end{split}
\end{equation}
We measure the response of magnetization $m$ to different small $\tau_0$ across the temperature $T$. We then extract the slope of $m(\tau_0)$, which gives the susceptibility curve according to its response-based definition, as shown in Fig.3(a). Remarkably, the resulting susceptibility agrees well with zero-field magnetization fluctuations, $(\langle M_{+}^2 \rangle - \langle M_{+} \rangle^2)/Nk_BT_{\text{eff}}$ with an effective temperature $T_{\text{eff}} \approx  3.0\, T$. This suggests the fluctuation-dissipation relation holds in the active spinner system, once the effective temperature could be rationalized independently, however, which would be highly nontrivial and lies beyond the scope of the present work. Note that the effective temperature exceeding the bath temperature probably arises from the additional noise contributed by the oscillating magnetic field and the interactions between spinners.

\begin{figure}[t]
	\includegraphics[width=0.48\textwidth]{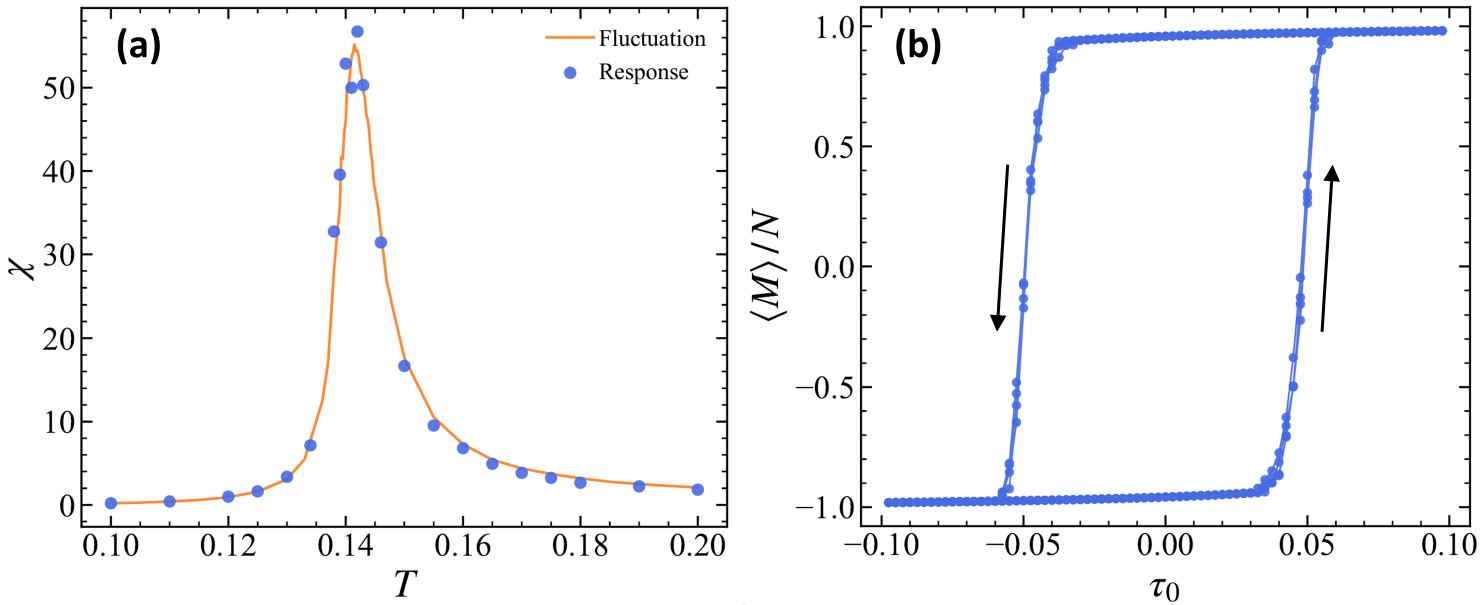}
	\caption{(a) Susceptibility obtained from the response scheme (points),  $\partial m_{+} / \partial \tau_0$, and the fluctuation scheme (curve), $(\langle M_{+}^2 \rangle - \langle M_{+} \rangle^2)/Nk_BT_{\text{eff}}$, with an effective temperature $T_{\text{eff}} \approx 3.0\, T$. The bias torque $\tau_0$ serves as an analog for the external field in the Ising model. (b) Hysteresis loops of the ferromagnetic-like spinner system, where the magnetization depends on the value of $\tau_0$ and its history.}
	\label{Fig3}
\end{figure}

Next, we examine the external field-induced first-order phase transition possible occurring in the present active system at a fixed temperature below $T_c$. To investigate this, a ferromagnetic-like system was prepared at a low temperature of $T = 0.11$ ($0.787\, T_c$) and a bias $\tau_0 = 0.1$, and relaxed to a steady state of almost all disks spinning counterclockwise. Subsequently, $\tau_0$ was slowly swept from $0.1$ to $-0.1$ over $6.4 \times 10^5$ magnetic-field cycles, and then back to $0.1$. This cyclic process was repeated several times to ensure the stability of the results. The magnetization $\langle M \rangle / N$ during this process is plotted in Fig.~\ref{Fig3}(b). The resultant hysteresis loops confirm the existence of the first-order phase transition in our system, similar to that observed in the equilibrium Ising model. 

\textit{Theory.---}
To elucidate the mechanism underlying the continuous phase transition, we first analyze orientational dynamics of a single magnetized disk in an oscillating magnetic field without thermal noise. By expanding the driving field ($\propto \text{sgn}[\sin(\omega_0 t)]$) into a Fourier series and retaining only the fundamental harmonic, the single disk dynamics---characterized by a perturbation parameter $\varepsilon = \frac{4B_0\mu_0}{\pi I}$ and a scaled friction coefficient $\frac{\gamma_r}{I} = \varepsilon\mu$---is simplified as
\begin{equation}\label{dimensionless_equation}
	\begin{aligned}
		\ddot{\theta} = -\varepsilon \mu \dot{\theta} - \varepsilon \sin(\omega_0 t)\sin\theta.
	\end{aligned}
\end{equation}
Eq.~(\ref{dimensionless_equation}) implies the presence of unidirectional rotation, as becomes clear by expanding the angular position asymptotically as $\theta(t) = \theta_0(t) + \varepsilon\theta_1(t) + \mathcal{O}(\varepsilon^2)$~\cite{Li2002Asymptotic}. The unperturbed $\mathcal{O}(1)$ dynamics dictates a phase-locked rotation, $\theta_0(t) = s\omega_0 t + \phi^*_s$, where $\phi^*_s$ refers to the pinned phase and the chirality index $s = \pm 1$ accounts for the $\mathbb{Z}_2$ symmetry breaking of rotation. 
Substituting $\theta_0(t)$ into the $\mathcal{O}(\varepsilon)$ equation and eliminating secular divergences yield the solvability condition, $\cos\phi^*_s = -\frac{\pi\gamma_r\omega_0}{2B_0\mu_0}$ (see SM for derivation), reflecting the balance of the effective driving torque and viscous dissipation under the phase-locking constraint $|\cos\phi^*_s| \le 1$. Integrating the remaining high-frequency component gives the $\mathcal{O}(\varepsilon)$ asymptotic solution:
\begin{equation}\label{asymptotic_solution}
	\begin{aligned}
		\theta(t) = s\omega_0 t + \phi^*_s - \varepsilon \frac{s}{8\omega_0^2}\cos(2\omega_0 t + s\phi^*_s) + \mathcal{O}(\varepsilon^2).        
	\end{aligned}
\end{equation}
Eq.~(\ref{asymptotic_solution}) yields two distinct deterministic attractors for the spin angular velocity, centered at $\pm\omega_0$. However, finite thermal noise induces stochastic transitions between them, rendering the single disk effectively bistable. To theoretically model this bistable dynamics, we phenomenologically map the synergistic interplay of external driving and viscous drag to an effective active torque, $A\dot{\theta} - B\dot{\theta}^3$ ($A > 0$ and $B > 0$). 

By extending this single-disk dynamics to the coupled many-body system in the long-wavelength continuum limit, we obtain the collective spatiotemporal evolution governed by the non-linear stochastic field equation:
\begin{equation}\label{eq12}
	\begin{aligned}
		\mathcal{I} \partial_t \Omega = \mathcal{A} \Omega - \mathcal{B} \Omega^3 + \mathcal{K} \nabla^2 \Omega + \xi,
	\end{aligned}
\end{equation}
with $\Omega(\bm{r},t) \equiv \dot{\theta}(\bm{r},t)$ for notational simplicity. $\mathcal{I} = I / l^2$ is the moment of inertia density, $\mathcal{K} = \gamma_fl^2/4$ the effective spatial stiffness, and $\mathcal{B} = B / l^2>0$ the nonlinear saturation (see SM for detailed
derivations). Crucially, $\mathcal{A} = A / l^2$ acts as a strictly non-thermal control parameter driving the system, while $\xi(\bm{r},t) = \zeta / l^2$ represents Gaussian thermal noise. While mean-field theory predicts temperature-independent symmetry breaking whenever $\mathcal{A}>0$, combining the Martin-Siggia-Rose-Janssen-de Dominicis (MSRJD) formalism~\cite{PhysRevA.8.423,janssen_lagrangean_1976,de_dominicis_c_techniques_1976} and dynamic renormalization group (RG) analysis reveals that this fundamentally neglects the destructive role of thermal fluctuations (see SM for details).

Evaluating the one-loop RG flow near the Wilson-Fisher fixed point shows that thermal noise upwardly renormalizes the macroscopic mass threshold. Consequently, the system is not always ordered for $\mathcal{A}>0$; instead, intense thermal fluctuations drive a continuous phase transition at a finite critical temperature $T_c$:
\begin{equation}\label{critical_temperature}
	\begin{aligned}
		k_B T_c = \frac{4 \pi \mathcal{I} \mathcal{K}}{3 \gamma}\cdot \frac{\mathcal{A}}{\mathcal{B}},
	\end{aligned}
\end{equation}
where $\gamma =\gamma_r / l^2$ is the friction density. At temperatures above $T_c$, thermal fluctuations ultimately destroy the pump-induced long-range order.
Finally, since the emergent Langevin dynamics [Eq.~(\ref{eq12})] exhibits a functional-derivative structure, the system relaxes to a Boltzmann-Gibbs-like steady state~\cite{kardar_statistical_2007}. Under a suitable field rescaling, the effective Hamiltonian of the spinner system maps exactly onto the Ginzburg-Landau-Wilson $\phi^4$ theory. This establishes that our active system belongs to the Model A dynamic universality class, with static critical exponents identical to those of the standard 2D Ising model.

\emph{Discussion and conclusion.---}
We propose a lattice model of flippable active spinners driven by an alternating magnetic field and coupled through nonconservative tangential interactions, demonstrating how nonequilibrium dynamical chirality unlocks collective ordering and criticality.

Crucially, this emergent Ising universality arises from microscopic physics fundamentally distinct from that of the conventional Ising model. Here, the chirality of each spinner originates from a genuine continuous dynamical degree of freedom---the angular velocity---and reversal proceeds through a continuous rotational trajectory. In contrast, the conventional Ising model represents each spin by a discrete variable $\pm1$, while its equilibrium Hamiltonian does not specify a microscopic switching pathway. Moreover, the spinners are persistently driven and coupled through nonconservative tangential interactions, which stands in sharp distinction to the equilibrium Ising model with conservative interactions. Last but not least, an isolated inertial spinner tends to retain its chirality owing to inertia and continuous energy injection; while, an isolated Ising spin can freely flip without any energy cost. Thus, the emergence of equilibrium Ising criticality from such active rotational dynamics illustrates how universal long-wavelength behavior can emerge from markedly different microscopic nonequilibrium processes.

Previous classical realizations of Ising-like physics have typically encoded the binary `spin' in particle displacement, orientation, or identity~\cite{Pieranski1983prl,Han2008nature,Abutbul2022prl,Harth2015pre,Hill2023jcp,Novinger2021pre,Plummer2020pre,Shokef2009prl,Zhou2017prx,Arnalds2016njp,Farhan2020prl,Hanakata2022prl,Khalil2012nc,Ma2014sm,Sarlah2005prl,Ottaviano2003prb}, or in circulating currents in superconducting rings~\cite{Davidovic1996prl,Davidovic1997prb,Hilgenkamp2003nature,Kirtley2005prb}. Here, instead, the two states correspond directly to opposite states of persistent physical rotation, completing the analogy between active spinners and electronic spin systems from anomalous transport to phase behavior. More broadly, promoting spinner chirality from a fixed attribute to a flippable dynamical degree of freedom opens collective pathways inaccessible to conventional fixed-chirality active systems.

\vspace*{\baselineskip}
\emph{Acknowledgments---}We thank Nan Luo and Yi Peng for helpful discussions. This work was supported by the National Key R\&D Program of China (Grant No. 2022YFF0503504), the National Natural Science Foundation of China (Grant Nos. 12274448, T2325027, 12374205, and 12604322), and the Shandong Provincial Natural Science Foundation (Grant No. ZR2024YQ017).

\vspace*{\baselineskip}
\emph{Data availability---}The data that support the findings of this article are not publicly available upon publication because it is not technically feasible and/or the cost of preparing, depositing, and hosting the data would be
prohibitive within the terms of this research project. The data are available from the authors upon reasonable request.

\bibliographystyle{apsrev}
\bibliography{main}


\end{document}